# TMSWarp: An Accelerated Implementation for Brain Stimulation Analysis

Steve Pieper, Isomics, Inc.

Lipeng Ning, Brigham and Women's Hospital

Methods for treating neuropsychiatric disorders, including Transcranial Magnetic Stimulation (TMS), involve introducing electromagnetic energy to leverage brain plasticity and modify neural circuits. To improve the planning and performance of these procedures, detailed simulations of electric fields and current flows in the brain are used to estimate the treatment effect of therapy protocols. Subject-specific brain scans provide the basis for these simulations, while numerical approaches such as the Finite Element Method (FEM), are used to solve for specific physical configurations. We present TMSWarp, an implementation of FEM for solving electromagnetic simulations of TMS, that uses Warp, to convert high-level Python syntax into GPU processing kernels. Warp can also automatically make the computation differentiable. We show a treatment optimization scenario where the TMS probe position is calculated to optimize the electric field at a selected anatomical point in the subject's brain. AI coding agents were used to accelerate software development and validate calculations. The optimization process can be run at interactive rates within our previously published SlicerTMS system. Once optimized and fully validated, we believe these methods offer important new directions for neuroscience and brain-science based clinical treatments. The TMSWarp package is open source and available at: https://github.com/pieper/TMSWarp.

# Introduction

This paper describes the development of TMSWarp, a numerical model of the electromagnetic fields in the human brain, created with the goal of improving our ability to optimally stimulate the brain for therapeutic effect. This topic has been extensively studied, with several well validated implementations of numerical solvers widely used for research and in clinical practice, however the computational cost of these simulations limits the fidelity and performance of the resulting implementations. Our contribution is a massively parallel and differentiable implementation of the core mathematics created using a novel combination of a modern programming model (Warp[1]) with an AI coding agent (Claude Code[2]), integrated with our research software system (3D Slicer).

# Transcranial Magnetic Stimulation and SlicerTMS

Our research is focused on improving our understanding of the response of the human brain to electromagnetic stimuli through navigated transcranial magnetic stimulation (TMS), in which pre-procedure imaging (MRI) is used to develop patient-specific treatment plans and computer tracking systems are used to guide the TMS probe to specific locations and orientations so that the delivered stimulus creates a preferred effect on the subject's brain. Computer simulations of the electromagnetic effects of TMS involve segmentation of the subject's MRI into spatially localized regions that are assigned numerical properties corresponding to their biological makeup. This allows techniques such as the Finite Element Method (FEM) to be used to solve the field equations on a patient-specific basis, and open source tools such as SimNIBS are widely used to study these phenomena.[3,4]

In previous work, we explored the use of deep learning techniques for rapid estimation of the electric field in the brain for a given patient and probe pose,[5] and integrated this system in the open source 3D Slicer software package,[6,7] resulting in the open source package SlicerTMS.[8] SlicerTMS supports interactive exploration of the TMS procedure by presenting a 3D rendering of the estimated induced electric field, for example, as a colored rendering on the surface of the subject's brain or as a volumetric field to indicate the spatial distribution of electric field peaks with respect to the patient anatomy. This earlier work allowed researchers to interactively explore the effect of different probe poses and TMS pulses for a given subject, but did not support automatic optimization of the TMS treatment plan.

# Coding Agents and Numerical Modeling

Coding agents have fundamentally changed the field of software development, and in some ways numerical modeling is an ideal domain for exploiting the power of large language models for rapid development and robust testing. In particular, numerical models of the behavior of electromagnetic fields in biological tissue have been widely studied and a wealth of theoretical and experimental results are available in the literature. This includes both closed form analytical solutions to specific forms of the problem, as well as software implementations with test suites that include both code and data for worked out examples. Modern LLM-based coding agents, such as Claude Code, are able to work with this material directly to both answer questions about how the code behaves and to implement and debug alternate versions using different languages or formulations. We primarily used Claude Code for these tasks, leveraging the range of models available at the time, but also used Google Gemini[9] and Microsoft Copilot[10] for additional research, cross-checking, and code maintenance tasks.

# TMSWarp

We relied on these abilities of the coding agents to integrate new features into SlicerTMS. We researched the underlying mathematics and numerical algorithms, examined the existing SimNIBS software implementation, but asked Claude not to copy it directly, and used SimNIBS documentation, examples, and testing infrastructure, together with other reference material, to create a new implementation that uses Warp, a Python-based GPU computing system developed by NVIDIA. We chose to use Warp as a platform for two main reasons: first, it provides a high-level syntax to express computing kernels and data management that integrates well with the rest of the Python scientific computing infrastructure; second, Warp computations can be made differentiable, allowing optimization with respect to parameters of the computation. The Warp-Python code is just-in-time compiled to CUDA C++ code and the Warp runtime manages the movement of data to-and-from CPU and GPU memory buffers.

TMSWarp therefore was fairly straightforward to implement, involving just one senior developer (SP), with a first version in approximately two weeks with only a few dozen git commits. The process involved formulating a detailed prompt describing the desired implementation and then iterating through the testing and debugging phases. In particular, a spherical mesh generated by the TMSWarp code, and the "ernie" head mesh from SimNIBS[11,12] were used for validations as shown in Figures 1 and 2. As a part of the development process, a pure NumPy/SciPy implementation of the FEM code was created in order to simplify the comparisons with the Warp implementation as the basis for CPU vs GPU timing. SimNIBS itself supports multiple linear algebra packages, but they were not explored in this work. The NumPy and Warp-based methods solve the same equations, but where the NumPy method uses the SciPy sparse direct LU decomposition with back substitution to solve for different dipole positions, the TMSWarp implementation uses a Jacobi-preconditioned conjugate-gradient solver, warm-started from previous solutions. Any residual numerical differences between TMSWarp and SimNIBS are likely to be due to the choice of linear algebra algorithm and parameters such as convergence thresholds for the CG code. We believe the differences are correctable, and the models can be made to agree to essentially arbitrary precision with further refinement as a trade-off against performance, but have not explored this extensively. The details of the development are in the github repository, along with benchmarks scripts, tests, and a CLAUDE.md file with the implementation details, which follow well-established Python and 3D Slicer integration patterns and are not particularly novel. Only a simple, single dipole simulation was included in TMSWarp, compared to the full suite of simulation scenarios from SimNIBS; we do not believe that this is an inherent limit of the approach, and more sophisticated multi-dipole models can be added to TMSWarp in the future.

The resulting integration of TMSWarp into SlicerTMS provides new implementation of features of potential value to TMS practitioners. First, the GPU implementation of E-field computation provides the basis for interactive exploration of TMS treatment options, in a similar manner to our earlier deep learning based methods, but with an FEM foundation that allows a wider range of problems to be addressed without requiring retraining of a neural network. We have not explored the exact performance or accuracy tradeoffs of a neural vs FEM based solution, but we note that a more performant FEM implementation will also support more rapid training of future neural implementations.

The second important feature enabled by TMSWarp is TMS targeting optimization based on the differentiable FEM implementation using the Warp kernels. This feature is currently in an experimental branch of SlicerTMS and is illustrated in Figure 3. A video demonstration of the optimization mode is available at the TMSWarp github repository referenced below. The mode is similar in spirit to earlier TMS conduction modeling and optimization work,[13,14] but is tuned for GPU performance and is integrated in SlicerTMS, providing the user with a draggable target point that can be positioned anywhere within the subject's gray matter, for example to the motor cortex or other clinical targets. The probe position is calculated to maximize the E-field magnitude at the element corresponding to the target point and at each iteration the position is moved to the closest spot 10mm from the skin surface. The probe model is updated to the current iteration location so the user can visualize the optimization in progress, which takes a few seconds to converge on a 1.3 million tetrahedral element mesh on modest commodity hardware, and watch the behavior of the optimizer in response to interactive changes to the target position. The probe's plane is adjusted to be tangent to the scalp and pointed generally superiorly. Probe orientation, pulse strength, and other TMS parameters are not currently included in the optimization. The optimization system uses a custom Python implementation of the Adam optimizer[15], which is proven to be efficient, although no alternative options were explored. As shown in the video, the system runs at interactive rates on a consumer-grade GPU (an NVIDIA 3070 in this case).

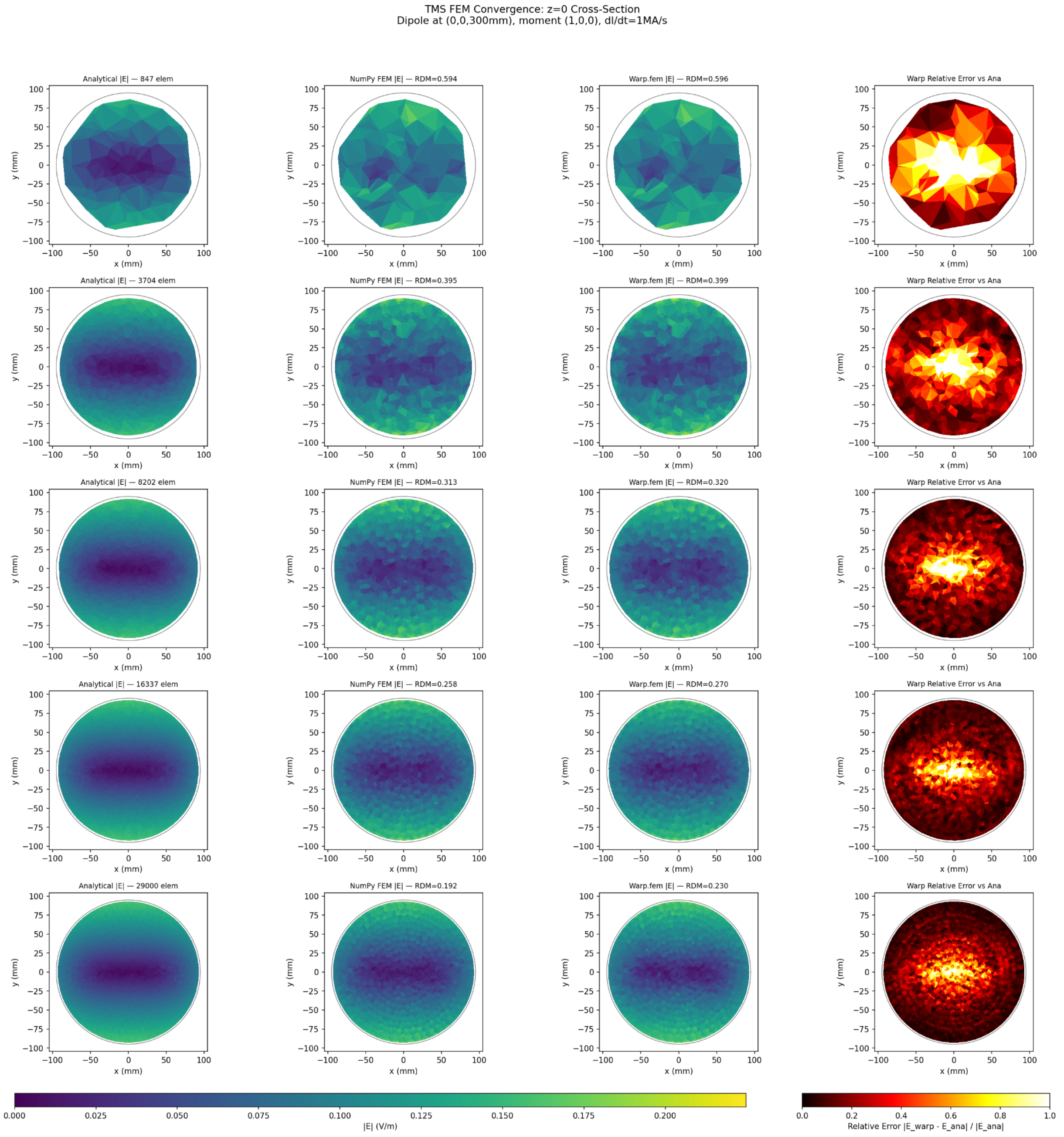

Figure 1: Comparison of analytical solution, NumPy implementation, and Warp implementation for spherical test case at multiple mesh resolutions. The validation is based on the Heller & van Hulsteyn (1992) analytical solution on a spherical conductor.[16]

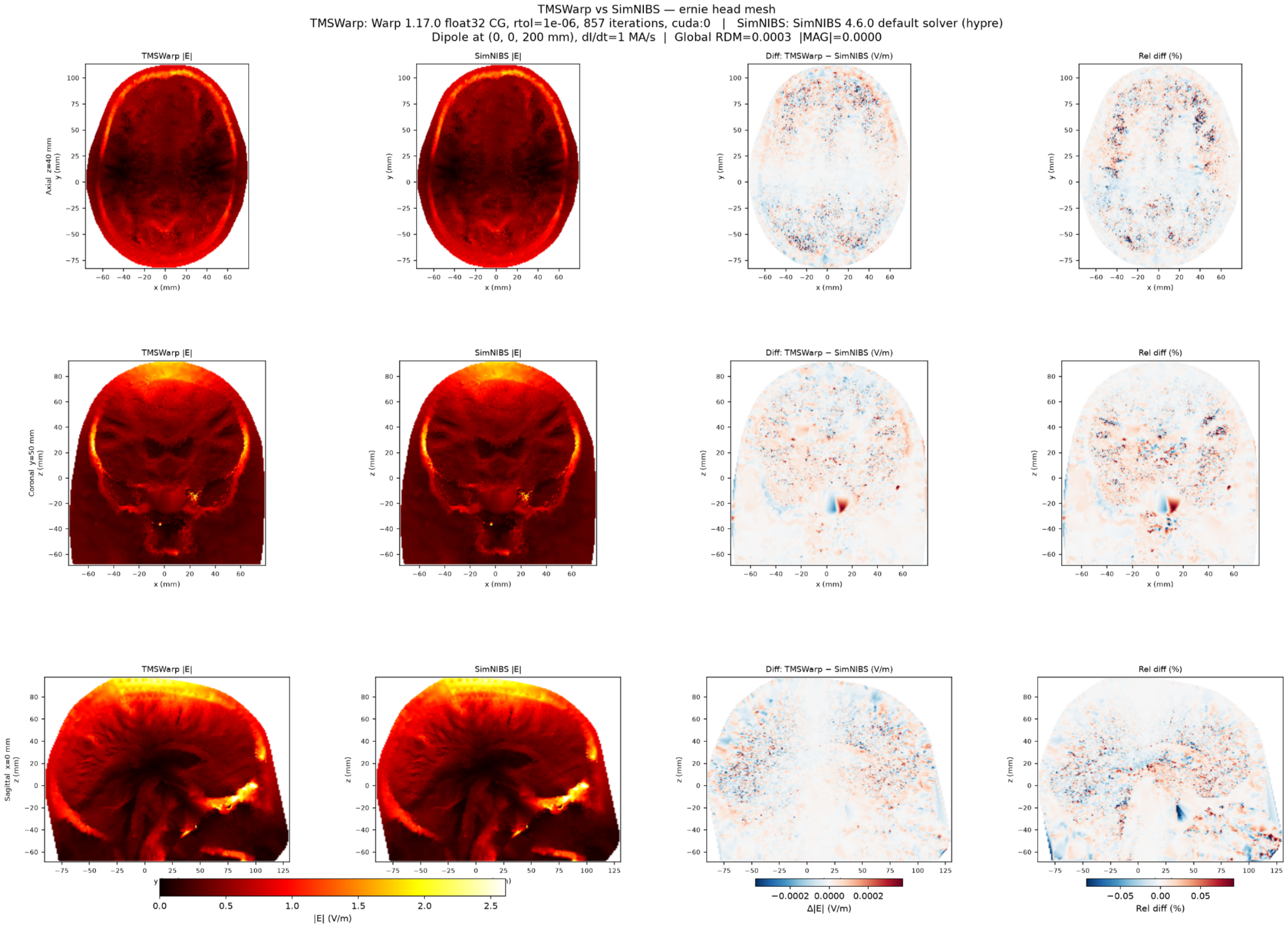

Figure 2: Comparison of TMSWarp to SimNIBS 4.6.0 default linear algebra solver on the ernie head mesh. Warp float32 CG at a tolerance of 1e-6, RDM 0.0003.

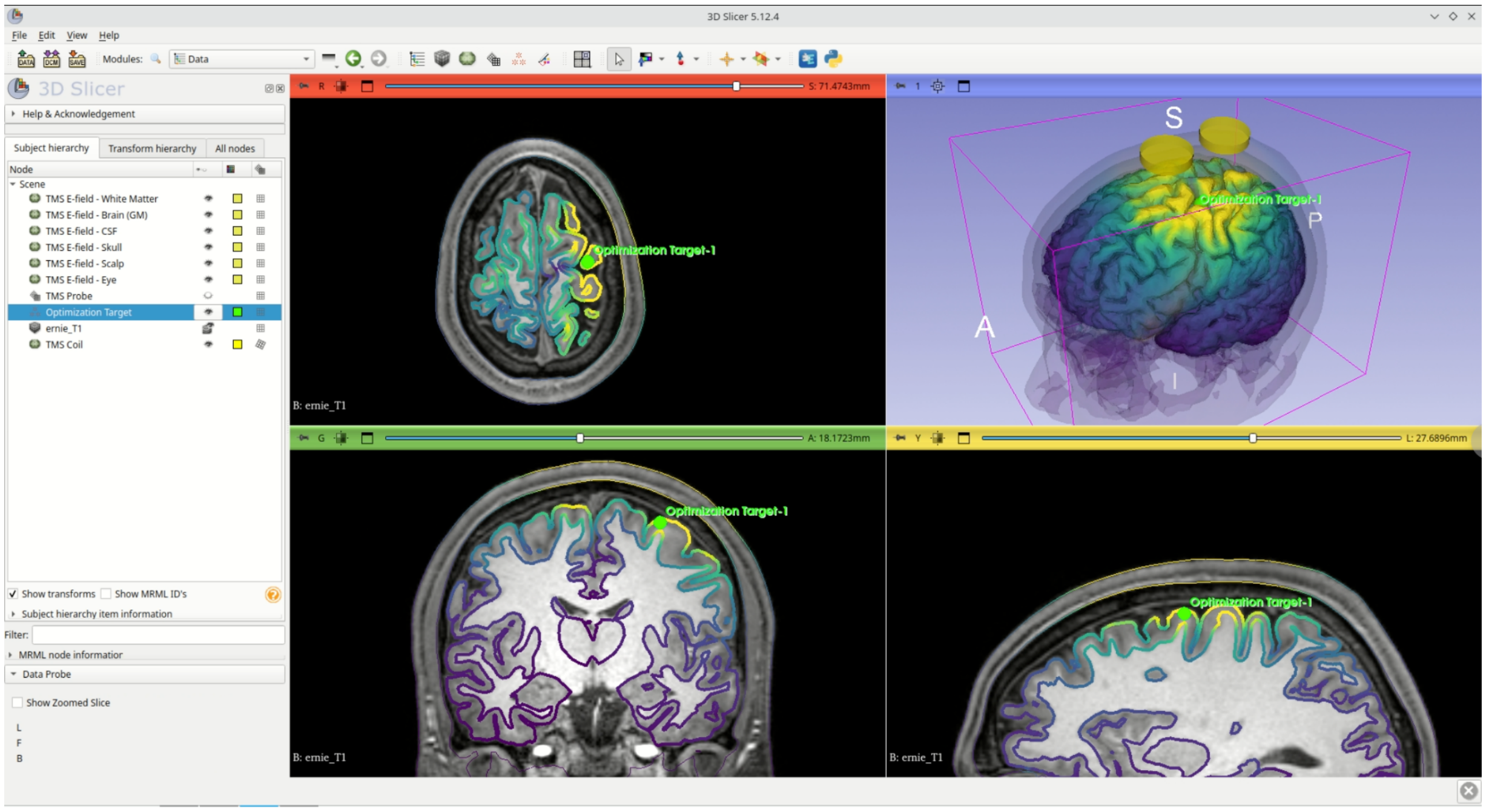

Figure 3: TMSWarp used for optimization of probe pose in SlicerTMS using the SimNIBS "ernie" data. Although presented solution is for a single-dipole simplified model, two disks are shown to graphically illustrate probe position and orientation.

# Conclusion and Future Work

Our research demonstrates the feasibility of interactive TMS simulation with optimization of treatment-related variables. Our open source implementation has been validated against analytical examples where feasible, and against an existing published and widely used implementation. Our use of the Warp programming system allows high-level scriptability, GPU accelerated execution, and differentiability to support optimization. The implementation demonstrates the efficiency of AI coding agents at supporting the rapid prototyping of complex numerical methods and that their work can be validated in much the same way that human coding efforts are validated.

This early implementation is not claimed to be faster or more accurate than existing codes, since many custom solutions are possible and performance depends heavily on the chosen discretization of the underlying physical phenomena and the hardware available. For example, the example problem posed here is linear, so electric fields for new probe positions can be calculated with backsubstitution and a matrix that needs only be assembled and decomposed once, meaning gradients can be approximated cheaply using central differences. However, more sophisticated problems, such as nonlinear models of neuronal response as part of the simulation will be computationally intensive and may benefit from GPU implementations. Optimizing mesh topologies or fitting material properties to observed signals, would require reassembly and refactoring of system matrices at each step, likely giving the automated gradients of the Warp system significant advantages. Similarly, computation and memory costs as a function of mesh density no doubt have a significant impact on the choice of solution method. There are many avenues we have not yet explored in this work.

We believe the optimization features demonstrated by TMSWarp can be effectively tested in human subjects with minimal risk. As described above, TMSWarp has been compared to ground truth analytical calculations and published numerical solutions; it has not to date been validated in any real physical or biological context. We have not fully designed human subject experiments, but several potential experimental avenues exist, leveraging existing clinical protocols. For example, current practice in TMS delivery is to calibrate magnetic pulse strength by moving the probe along the portion of the scalp known to be near the hand area of the motor cortex and adjusting the pulse strength to elicit finger twitches in the subject. This method is then used to calibrate the pulse strength for delivery of therapeutic doses to targets such as the scalp over the dorsolateral-prefrontal cortex, which is localized either through the practitioner's anatomical knowledge or neuronavigation. While we have not yet performed this experiment, it seems feasible to us that we could use the TMSWarp model derived from the subject's MRI scan to calculate the subject-specific optimal probe pose and pulse strength that would stimulate the target finger twitch and compare that prediction against experimentally observed results. Such experiments might be done with no change to existing protocols and would introduce little or no additional risk to the subjects, while providing potentially valuable new ground truth that could be used to examine and possibly optimize underlying physical assumptions, such as the bioelectric properties of the tissues, that are inherent in the process of mapping pre-procedure data into therapeutic dose plans.

Beyond finger twitches, several other transient measurable effects can be induced via TMS, and these may be used for TMSWarp validation, basic neuroscience research, and even optimized therapy. Neurological effects such as the generation of phosphenes by stimulating the visual cortex, speech arrest by stimulating Broca's area in the inferior frontal gyrus of the frontal lobe, or alteration of brain wave patterns as measured by EEG are all reproducible in a controlled laboratory setting using well established methods. Any of these phenomena are potential targets for experiments through which we could test hypotheses related to the ability of subject-specific optimized magnetic stimulation protocols to yield precise and measurable neurologic effects. Not only would such experiments validate our biophysical models of the brain, they would help us develop working models of neural circuits and functional networks. The most impactful long-term goal for this work, but most difficult to design and verify, will be the simulation and optimization of therapeutic interventions involving repetitive TMS (rTMS) where treating conditions such as depression involve inducing lasting changes to the function of deep brain structures. Simulation of such neuroplasticity is not yet modeled in TMSWarp, and will probably involve the development of biophysical models of neurological phenomena that are very difficult to characterize experimentally; optimization of those models via simulation may be critical to the process of developing a complete understanding of the underlying biology. The combination of a high-level and expressive numerical computing language (Warp) with automatic differentiation for optimization and hardware accelerated solvers should provide an ideal platform for evidence-driven implementation of these more faithful models.

Although the authors have significant experience in implementing numerical models and have written FEM solver codes from scratch in the past, the implementation of TMSWarp features reported here would in our opinion not have been feasible by a single human investigator within the resources available as a component of a standard NIH grant. The increased implementation speed opens the possibility of investigating more detailed simulations and more elaborate treatment planning software than would previously have been feasible. The overall field of non-invasive brain stimulation, including external magnetic, electrical, or focused ultrasound energies, or indeed invasive methods such as implantable electrodes, stand to be significantly influenced through the continued development of ever more faithful simulations supported by higher resolution brain scanning and improved understanding the biological mechanisms underlying clinical conditions. The ability to more precisely simulate, plan, perform, and assess the long-term effect of these procedures has the potential to significantly improve treatments for psychiatric and neurological conditions. At the same time, the reliance on AI coding tools leaves open the question of how much additional testing and validation will be required to feel justified in using code created using AI implementations on human subjects. We will be working closely with our clinical colleagues and the Institutional Review Board at our institution to explore these issues.

# Source Code Availability

The TMSWarp software is licensed under the Apache 2.0 License and is available at https://github.com/pieper/TMSWarp. TMSWarp does not depend on 3D Slicer source code, and was designed to be usable in other software contexts, such as headless batch analyses or large cohorts or in parameter space explorations. We note that SimNIBS is released under the GPL-3.0 license, and while TMSWarp does not rely on SimNIBS, it was clearly inspired by SimNIBS and users of TMSWarp should evaluate the licensing that might apply to any derived work. While the developers of TMSWarp instructed Claude Code to create an independent implementation and to only use SimNIBS for validation, the legalities of software licensing for any particular use are beyond the scope of this presentation. The source code for the TMS probe position optimization within SlicerTMS is released under the MIT License and is available at: https://github.com/SlicerTMS/SlicerTMS/blob/tmsservice/Experiments/TMSService.py.

# AI Disclosure

This article describes the use of AI technology to accelerate and optimize the development of research software. AI was used to perform background research and to evaluate existing technologies, and was used to implement and validate the resulting software. AI was also used in preparation of the figures. The text contents of this paper were written by the authors and not generated by AI, with some AI help to ensure technical correctness.

# Acknowledgements

This work is supported by NIH National Institute of Mental Health, award number 5R01MH136160, "Precision TMS with integrated visualization and analysis of real-time E-field and EEG source imaging". The content is solely the responsibility of the authors and does not necessarily represent the official views of the National Institutes of Health.

# Bibliography

1. Macklin, M. Warp: Differentiable Spatial Computing for Python. in *ACM SIGGRAPH 2024 Courses* 1–147 (ACM, New York, NY, USA, 2024).
2. Anthropic. Claude Code. https://github.com/anthropics/claude-code (2026).
3. Saturnino, G. B., Madsen, K. H. & Thielscher, A. Electric field simulations for transcranial brain stimulation using FEM: an efficient implementation and error analysis. *J. Neural Eng.* **16**, 066032 (2019).
4. Saturnino, G. B. *et al.* SimNIBS 2.1: A comprehensive pipeline for individualized electric field modelling for transcranial brain stimulation. in *Brain and Human Body Modeling* 3–25 (Springer International Publishing, Cham, 2019).
5. Xu, G., Rathi, Y., Camprodon, J. A., Cao, H. & Ning, L. Rapid whole-brain electric field mapping in transcranial magnetic stimulation using deep learning. *PLoS One* **16**, e0254588 (2021).
6. Pieper, S., Halle, M. & Kikinis, R. 3D Slicer. in *2004 2nd IEEE international symposium on biomedical imaging: nano to macro (IEEE Cat No. 04EX821)* 632–635 (IEEE, 2004).
7. Fedorov, A. *et al.* 3D Slicer as an image computing platform for the Quantitative Imaging Network. *Magn. Reson. Imaging* **30**, 1323–1341 (2012).
8. Franke, L. *et al.* SlicerTMS: Real-time visualization of Transcranial Magnetic Stimulation for mental health treatment. *ArXiv* https://www.ncbi.nlm.nih.gov/pubmed/37292474 (2024).
9. Gemini Team Google: Rohan Anil *et al.* Gemini: A family of highly capable multimodal models. *arXiv [cs.CL]* (2023) doi:10.48550/arXiv.2312.11805.

10. Microsoft Copilot: Your AI companion. *Microsoft Copilot: Your AI companion* https://copilot.microsoft.com.
11. Puonti, O. *et al.* Accurate and robust whole-head segmentation from magnetic resonance images for individualized head modeling. *Neuroimage* **219**, 117044 (2020).
12. Nielsen, J. D. *et al.* Automatic skull segmentation from MR images for realistic volume conductor models of the head: Assessment of the state-of-the-art. *Neuroimage* **174**, 587–598 (2018).
13. Weise, K., Numssen, O., Thielscher, A., Hartwigsen, G. & Knösche, T. R. A novel approach to localize cortical TMS effects. *Neuroimage* **209**, 116486 (2020).
14. Gomez, L. J., Dannhauer, M. & Peterchev, A. V. Fast computational optimization of TMS coil placement for individualized electric field targeting. *Neuroimage* **228**, 117696 (2021).
15. Kingma, D. P. & Ba, J. Adam: A method for stochastic optimization. *arXiv [cs.LG]* (2014) doi:10.48550/arXiv.1412.6980.
16. Heller, L. & van Hulsteyn, D. B. Brain stimulation using electromagnetic sources: theoretical aspects. *Biophys. J.* **63**, 129–138 (1992).